# Performance as a Path: Function-on-Scalar and Scalar-on-Function Regression for Comparing Trading-Strategy Backtest Paths

Krzysztof Ozimek[*]

## Abstract

Standard—or more modern, probabilistic—strategy evaluation compresses an entire backtest into a handful of scalar statistics (performance measures), or random variables built around them, discarding information about a strategy’s own performance trajectory, and about how two strategies’ performance paths co-evolve conditionally on a scalar- or path-valued regressor. This paper introduces a path-based framework for comparing trading-strategy performance using functional data analysis (FDA), implemented through function-on-scalar regression (FoSR) and scalar-on-function regression (SoFR). We demonstrate it on the reference-relative performance paths of three illustrative long/flat strategies—a model-driven entry rule, an uninformed random baseline, and a buy-and-hold reference—simulated over a five-year S&P 500/SPY holdout and cut into 62 non-overlapping windows. FoSR regresses each window’s whole reference-relative performance curve on the reference’s own within-window maximum drawdown; SoFR regresses each window’s end-of-window performance on the reference’s own within-window cumulative-return curve. Across both regressions and two complementary path-summary statistics (signed mean and root-mean-square), the uninformed single-seed random strategy is consistently 2.4–3.0× more reactive to reference-path conditions than the model-driven strategy—a contrast invisible to endpoint statistics alone. The exercise is offered as a demonstration of a novel path-based strategy-assessment methodology, not as a claim of validated trading skill.

[*] Independent Researcher, Warsaw (Poland). ORCID: https://orcid.org/0009-0005-5210-9205.
E-mail: contact@drkrzysztofozimek.com

# 1. Introduction

A quantitative trading strategy is usually judged by a set of scalar statistics (performance measures)—such as a cumulative return, a Sharpe ratio, a maximum drawdown (Sharpe 1994; Lo 2002; Bacon 2023, Ch. 4–5). These numbers answer how much was earned, how efficiently it was earned, on average, per unit of dispersion, or how large the worst peak-to-trough loss was, but none of them answers when during a backtest a strategy’s advantage over an alternative appeared, grew, or reversed, nor how strongly that advantage tracked the state of the reference market itself. A strategy’s realized performance over any evaluation window is not a number; it is a path. Collapsing that path to some scalars before any comparison is made is a choice, not a necessity, and it discards exactly the information a path-aware method could recover. This path can be, moreover, a risk object in the sense of ISO 31000’s definition of risk as the “effect of uncertainty on objectives” (ISO 2018)—a deviation from an explicit, assumed objective—rather than a property of the strategy’s own returns taken in isolation, which is what the classical scalar statistics above actually summarize.

This gap is not merely conceptual. The classical market-timing literature already regresses realized strategy returns on a market indicator to separate “timing” from “selectivity” skill (Fama 1972; Henriksson and Merton 1981), and event-study methodology has long tracked a benchmark-relative cumulative return horizon by horizon after an anchor date rather than only at one terminal point (Kliger and Gurevich 2014). Both traditions implicitly recognize that path shape carries information a single endpoint number loses—but neither treats the whole realized performance path itself as the object of a joint statistical model with its own fitted coefficient functions and confidence bands. Functional data analysis (FDA) supplies exactly that machinery (Crainiceanu, Goldsmith, Leroux and Cui 2024), yet, to the best of our knowledge, it has not previously been applied to compare whole backtest-performance paths of competing discretionary or model-driven trading strategies against each other and against a fixed, investable reference.

This paper closes that gap with a small, deliberately simple worked example. Three long/flat strategies are simulated, out of sample, over a real five-year S&P 500 / SPY holdout under real transaction costs: a strategy whose entries are driven by a Generalized Additive Model for Location, Scale and Shape (GAMLSS; Rigby and Stasinopoulos 2005), an uninformed strategy whose entries are an independent Bernoulli draw calibrated to match the GAMLSS-strategy’s own trading intensity, and a passive buy-and-hold reference. Each active strategy’s cumulative log-performance, re-based against the buy-and-hold reference and re-anchored at the start of each of 62 non-overlapping 20-day windows, defines a reference-relative performance path. Two regressions are then fit on these paths: a function-on-scalar regression (FoSR) of the whole within-window path on the reference’s own within-window maximum drawdown, and a scalar-on-function regression (SoFR) of each window’s end-of-window performance on the reference’s own within-window cumulative path. Because both regressions are fit identically for both active strategies, the strategy-vs-strategy comparison is recovered by direct subtraction of the two fitted coefficient curves, with no separate model required.

The paper’s aim is narrow and stated precisely so as not to be mistaken for something broader: it is a demonstration that this path-based, functional-regression comparison is estimable, interpretable, and informative on a real (if small and illustrative) dataset—not a claim that either active strategy possesses validated trading skill, nor a fully-developed inferential framework with simulation-validated coverage guarantees. The GAMLSS-strategy itself is presented as a first-pass, intentionally simple construction (a fixed distributional family, a single regressor, a holdout-blind threshold) meant to serve as a legible starting point for later extension, not as a finished trading system. This scoping is deliberately narrower than an earlier conceptual draft of this project, which had sketched a larger validation program (Monte Carlo coverage checks, a forward-testing protocol, an ex-ante risk layer); none of that program has yet been built, and this paper reports only what has actually been estimated.

The remainder of the paper is organized as follows. Section 2 reviews the scalar performance-evaluation literature this paper departs from, the FDA/functional-regression methodology it builds on, the GAMLSS framework used to generate one strategy’s entry signal, and the backtesting-rigor literature it borrows discipline from. Section 3 describes the data: the two underlying series, the train/holdout split, the three simulated strategies, and the window construction. Section 4 specifies the GAMLSS entry rule, the null baseline, the cost model, and the FoSR/SoFR regression design. Section 5 reports the fitted results. Section 6 discusses what the comparison does and does not show, together with its caveats. Section 7 concludes.

# 2. Literature review

Four literatures bear on this paper, and none of them, individually, covers what it does.

## 2.1 Scalar performance evaluation

The dominant practice for judging a trading strategy is a set of scalar performance measures computed over an evaluation window—the Sharpe ratio and its properties (Sharpe 1994; Lo 2002), and the wider family of return/risk and drawdown-based statistics cataloged in practitioner references such as Bacon (2023, Ch. 4–5). A further refinement treats the Sharpe ratio probabilistically rather than deterministically. Lo (2002) derives the Sharpe ratio’s own asymptotic sampling distribution, and Bailey and López de Prado (2014) correct it for selection bias, backtest overfitting, and non-normality via the Deflated Sharpe Ratio. More recently, López de Prado (2026) proposes a new inference standard addressing common errors in Sharpe-ratio testing—neglected sampling variance, unrealistic i.i.d.-Normal assumptions, and inadequate multiple-testing corrections—and Wong (2026) derives a Bartlett-type correction for small-sample accuracy and extends inference to testing the homogeneity of Sharpe ratios across multiple strategies. This literature makes the scalar’s own estimate more trustworthy; it does not make the object being estimated any less a single number computed once per evaluation window.

## 2.2 Functional data analysis and functional regression

Functional data analysis treats whole curves—not single summary numbers—as the unit of observation and inference, a perspective established by Ramsay and Silverman (1997) and developed in later textbook treatments including Kokoszka and Reimherr (2017) and, most recently, Crainiceanu, Goldsmith, Leroux and Cui (2024), who also lay out the three regression types used or referenced in this paper’s design: function-on-scalar (FoSR), scalar-on-function (SoFR), and function-on-function (FoFR) regression, each estimable with penalized-spline machinery built on the generalized additive modeling framework of Wood (2017).

Within finance, functional methods have already been put to direct use in investment and trading contexts—an early systematic treatment applied functional principal component analysis to implied-volatility-surface and yield-curve dynamics (Benko 2006), forecasting next-day intraday index returns from 5-minute return curves (Shang 2017), nonparametric functional forecasts of aggregate market excess returns shown to generate real economic value for a mean-variance investor (Caldeira, Gupta and Torrent 2020), a function-on-function capital asset pricing model estimating a bivariate coefficient surface between intraday asset and market returns (Beyaztaş, Ji, Shang and Wu 2025), and buy/hold/sell trading signals built directly from functional principal-component and discriminant analysis (Mallamo, Hoang, Azarian and Pecht 2025). These examples are deliberately illustrative, but to the best of our knowledge, none of them, or any other prior work, applies functional data analysis to backtesting itself—comparing competing trading strategies’ own realized performance paths against each other and against a reference.

As to descriptive visualization of functional data, Sun and Genton’s (2011) functional boxplot—the curve-valued analog of the ordinary boxplot for a scalar-valued sample, built on the band-depth ordering of López-Pintado and Romo (2009) and compared by its authors against the alternative rainbow-plot/bagplot approach of Hyndman and Shang (2010)—supplies a principled way to show a sample of performance paths’ central tendency and outliers without collapsing them to scalars first.

## 2.3 GAMLSS framework

Generalized Additive Models for Location, Scale and Shape (GAMLSS; Rigby and Stasinopoulos 2005) extend ordinary GAM estimation to model every distributional parameter, not only the conditional mean, as a smooth function of covariates, using the same penalized-spline estimation engine as the regressions above; Stasinopoulos, Rigby, Heller, Voudouris and De Bastiani (2017) and Rigby, Stasinopoulos, Heller and De Bastiani (2020) set out the resulting modeling framework and its implementation in R at book length, and Stasinopoulos, Kneib, Klein, Mayr and Heller (2024) extend it into a general distributional-regression treatment. That is what makes GAMLSS suitable for modeling a conditional return distribution’s location and scale jointly, as this paper’s entry-signal model does.

GAMLSS has already been applied to distributional forecasting in energy and financial markets—short-term electricity-price distributions (Serinaldi 2011), a signal-regression extension of GAMLSS modeling both the expectation and variance of daily stock returns from lagged liquidity curves (Brockhaus, Fuest, Mayr and Greven 2018), and U.S. stock-market return distributions (Ugwunze, Iworiso, Stasinopoulos and Hossain 2026)—and extended to non-homogeneous Markov-switching regimes in equity and energy prices (Ammann, Adam and Koslik 2026). These examples are deliberately illustrative, but to the best of our knowledge, none of them, or any other prior work, uses GAMLSS as the engine generating a trading strategy’s own entry signal, as this paper’s GAMLSS-strategy does.

## 2.4 Benchmarking and backtesting rigor

Two further bodies of work, taken together, discipline how the reference and the backtest itself are handled. Platen and Heath’s (2006/2010) benchmark approach to quantitative finance formalizes a security’s value measured in units of a benchmark portfolio—their growth-optimal portfolio (GOP), a model-defined, pricing-theoretic object. This paper’s reference is different in kind: an investable, pre-fixed empirical asset (buy-and-hold SPY), and the reference-relative path of length $W$ (Section 3.4) is an empirical regression object, not a pricing input—the two constructions are, to our knowledge, among the closest theoretical relatives to one another in the literature, but serve different purposes and should not be conflated. Bacon’s (2023) treatment of geometric excess return and benchmark-practice standards (investable, specified in advance, never retrospectively changed) is the direct precedent for this paper’s own choice of a fixed, investable reference fixed before any analysis.

On backtesting discipline specifically, López de Prado (2018) catalogs the dangers of backtest overfitting, selection bias, and non-causal cross-validation, and his purging/embargo discipline and deflated Sharpe ratio serve as the standard against which this paper’s holdout-blind calibration choices (the GAMLSS model trained strictly before the holdout; the entry threshold and the null baseline’s entry rate both calibrated from the training subset, not the holdout) are deliberately checked. Pardo (2008) is the practitioner-origin source for walk-forward, out-of-sample strategy testing; McNeil, Frey and Embrechts (2015) supply the general risk-measurement and predictive-distribution-backtesting vocabulary; Kliger and Gurevich’s (2014) event-study methodology—a benchmark-relative cumulative path, anchored at a fixed point and tracked horizon by horizon—is, to our knowledge, among this paper’s nearest methodological neighbors outside of FDA itself, differing mainly in using an investable reference instead of a modeled “normal return,” and in regressing the whole path jointly rather than averaging point by point across events. Zakamulin (2017) is a precedent for tracking a technical trading rule’s edge over a passive buy-and-hold reference as it evolves through time, via a rolling scalar Sharpe-ratio difference—this paper’s $W_i^X(s)$ (Section 3.4) pursues the same underlying idea for each active strategy $X$ against the buy-and-hold reference, though with a different statistic (unadjusted relative return rather than a risk-adjusted ratio) and in curve rather than scalar form; the direct strategy-vs-strategy contrast $D_i^{\mathrm{AB}}(s) = W_i^{\mathrm{A}}(s) - W_i^{\mathrm{B}}(s)$ (Section 3.4) is a separate, complementary comparison the same construction makes available, not itself a generalization of Zakamulin’s buy-and-hold-specific design.

Taken together: the scalar-evaluation literature already senses that one number is not enough—some widen the toolkit to a larger family of scalar statistics, others refine a single statistic into an inferential object supporting hypothesis tests between strategies—but neither moves past comparing strategies point by point rather than as whole paths; the FDA literature has the machinery to model whole paths but has not, to our knowledge, been pointed at competing strategies’ backtest-performance curves; GAMLSS contributes a flexible distributional-regression engine, applied here to generate one of the two strategies’ own entry signal rather than to assess performance after the fact; and the backtesting-rigor literature supplies the discipline (investable, pre-fixed references; holdout-blind calibration; causal, non-leaking construction) that keeps the exercise honest. This paper sits at the intersection of the four.

# 3. Data

## 3.1 Source and series

All daily adjusted close price data are sourced from the EODHD (EODHD APIs, n.d.), a single licensed vendor—the paper documents this choice rather than attempting a multi-source reproducibility scheme. Two series are used, deliberately for different purposes. `GSPC.INDX` (the S&P 500 index itself, continuous since 1927, free of ETF tracking-error or dividend-adjustment noise) is used to construct both the GAMLSS model’s regressor and its forward target. `SPY.US` is merged in only afterwards, as the tradable instrument actually bought and sold in every simulated backtest and as the buy-and-hold reference—it is never used to construct the regressor or target, so that the signal-construction stage and the tradable-execution stage draw on genuinely separate information.

## 3.2 Train/holdout split

**Table 1** Train/holdout split: row counts, date ranges, and role of each subset

| Subset | Rows | Date range | Role |
| --- | --- | --- | --- |
| Training | 7,255 | 1993-02-01 to 2021-11-18 (~28.8 years) | GAMLSS estimation and all holdout-blind calibration (entry threshold, null-baseline entry rate) |
| Holdout | 1,254 | 2021-11-19 to 2026-11-18 (~5 years) | Signal generation, backtest, and the entire FDA-beta regression stage—untouched by the fit |

This split is not incidental (Table 1): the FDA-beta analysis must run on data the GAMLSS model never saw during estimation, or the exercise would be circular—a model informed by the very period later analyzed for path characteristics.

## 3.3 The three strategies and their performance paths

**Table 2** The three strategies (A, B, C) and their entry mechanisms

| Strategy | Entry mechanism |
| --- | --- |
| A | Long when a pretrained GAMLSS model’s entry probability $p_t$ exceeds a training-calibrated threshold |
| B | Uninformed null baseline; identical mechanics, entry is an independent Bernoulli draw |
| C | Buy-and-hold `SPY.US`; one purchase at holdout start, held throughout |

All three strategies trade whole shares of `SPY.US` from a common $10,000 starting capital, under identical real Interactive Brokers (IBKR) Fixed-plan commission formulas, over the identical holdout. Strategies A and B share an identical one-position-at-a-time, $h = 5$-trading-day holding state machine; only the entry trigger differs between them (Table 2). This construction is deliberately demonstrative: its purpose is to generate three genuinely distinct, real NLV (net liquidation value) paths that then serve as the empirical material for the FDA-beta regressions, not to validate a production trading system. Full mechanics are specified in Section 4; the realized backtest outcome is reported in Section 5.1.

## 3.4 Window construction and the reference-relative path

The 1,254-trading-day holdout is cut into non-overlapping windows of $W = 20$ trading days, giving $\lfloor 1254/20 \rfloor = 62$ complete windows (14 trailing days unused). Windows are non-overlapping specifically to avoid the serial-correlation problem that would otherwise affect whole performance curves, in the same spirit as the non-overlapping design already used for the GAMLSS target itself. For window $i$, horizon $s \in [0, S]$, and strategy $X \in \{\mathrm{A}, \mathrm{B}\}$:

$$W_i^X(s) = \ln \frac{V_X(t_i + s)/V_X(t_i)}{V_C(t_i + s)/V_C(t_i)}, \qquad W_i^X(0) = 0 \tag{1}$$

where $V_X$ is strategy $X$’s NLV path and $V_C$ is the buy-and-hold reference’s own NLV path. $W_i^X(s)$ is therefore strategy $X$’s cumulative log return over the window, net of the reference’s own cumulative log return over the same window, re-based to zero at every window’s start. Setting $X = \mathrm{C}$ in this formula gives $W_i^{\mathrm{C}}(s) \equiv 0$ identically—the reference cannot be relative to itself—so only $W_i^{\mathrm{A}}(s)$ and $W_i^{\mathrm{B}}(s)$ are non-degenerate response objects; the direct strategy-vs-strategy comparison $D_i^{\mathrm{AB}}(s) = W_i^{\mathrm{A}}(s) - W_i^{\mathrm{B}}(s)$ is derived from these, not separately constructed. In ISO 31000’s sense of risk (Section 1), $W_i^{X}(s)$ is strategy $X$’s deviation from the explicit, assumed objective $V_{\mathrm{C}}$, not a property of $V_X$’s own returns taken in isolation.

## 3.5 Descriptive display: functional boxplots

Before any regression is fit, the sample of 62 window-level curves for $W^{\mathrm{A}}$, $W^{\mathrm{B}}$, $D^{\mathrm{AB}}$, and the reference’s own cumulative path $\widetilde{W}^{\mathrm{C}}$ is displayed with the functional boxplot of Sun and Genton (2011): the median curve (by modified band depth), a 50% central region, a non-outlying envelope, and any curve departing from that envelope at any point of the domain, flagged as a shape or magnitude outlier, computed with the `fdaoutlier` package (Ojo, Lillo and Fernandez Anta 2023). This descriptive step belongs here, in Data, because it makes no regression or inferential claim of its own—it is the plot-half of the usual table-and-plot pairing in an empirical paper, applied to curve-valued rather than scalar objects (Figures 1 and 2). At the final grid point ($s = 19$), window-level end values range from $-6.03\%$ to $+4.26\%$ for Strategy A and from $-6.81\%$ to $+8.76\%$—already visible here, the wider range for Strategy B foreshadows the greater reactivity documented in Section 6.

**Figure 1** Functional boxplot of Strategy A’s reference-relative path

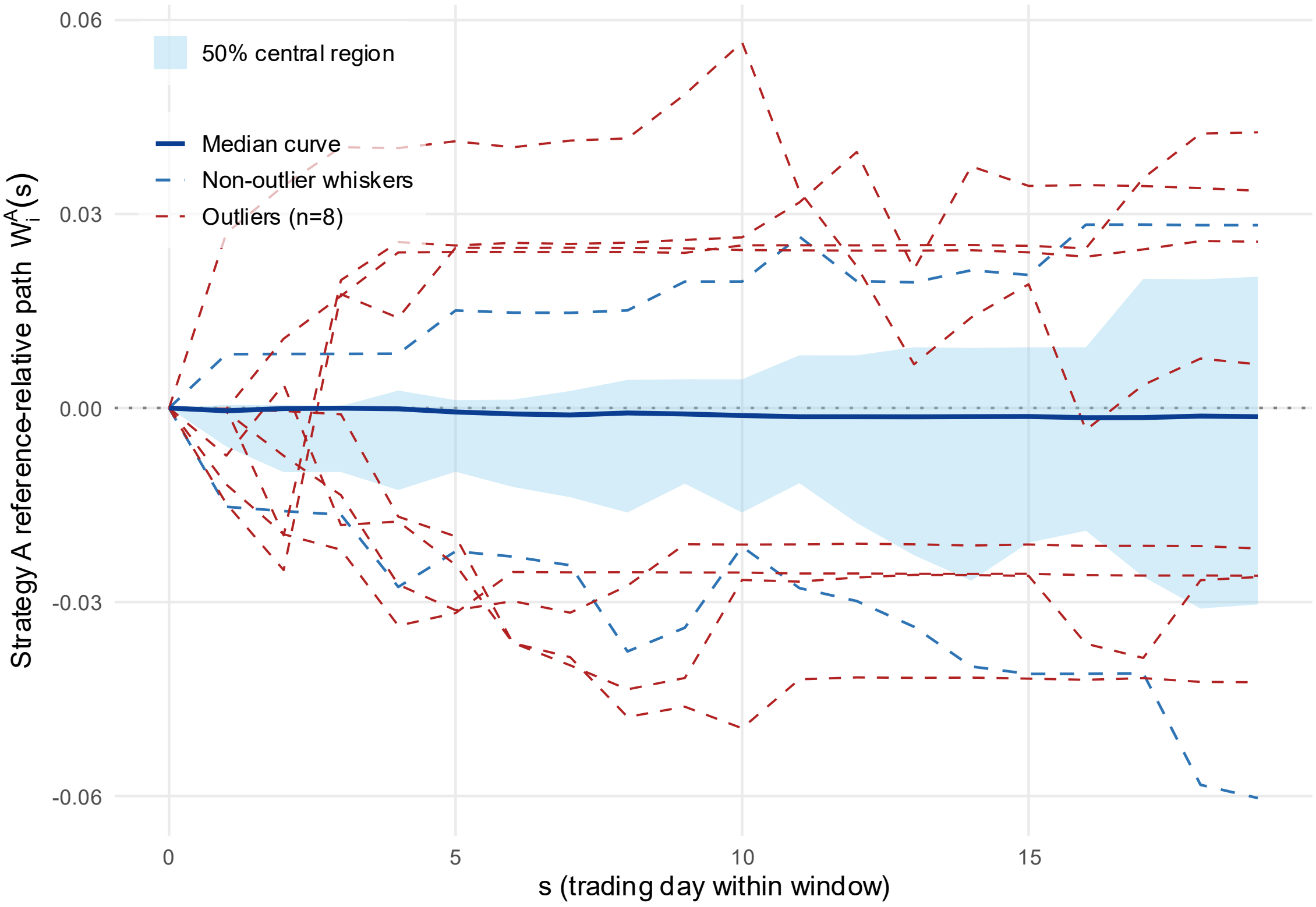

Windows are not statistically exchangeable: they are ordered in calendar time and can share market-regime conditions even though non-overlapping. This does not invalidate the functional-boxplot display, which carries no exchangeability assumption, but a window flagged as an outlier is outlying relative to the pooled sample, not necessarily surprising given its neighbors in time—a caveat carried forward into Sections 5 and 6.

**Figure 2** Functional boxplot of Strategy B’s reference-relative path

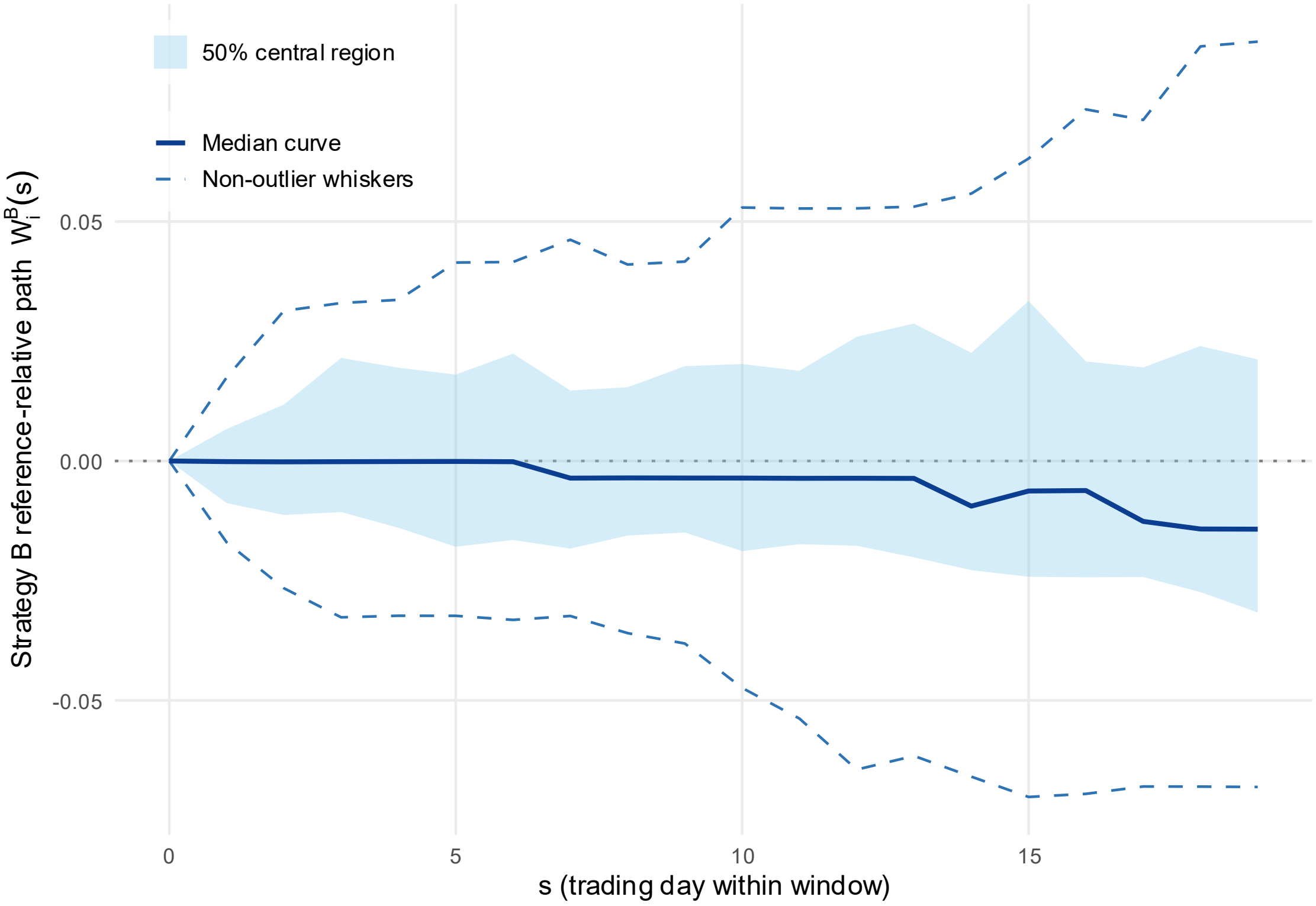

## 3.6 Data limitations

- Single licensed data vendor, the EODHD (EODHD APIs, n.d.)—no independent cross-source reproducibility check.
- One realized five-year holdout and one seeded draw of the Random strategy: the reported comparison describes this specific run, not the Random strategy’s expected behavior over many possible draws (Section 6.4).
- 62 non-overlapping but non-exchangeable windows: a modest sample for curve-valued regression, addressed directly in Sections 5 and 6.

# 4. Methodology

## 4.1 GAMLSS entry-signal model (Strategy A)

The regressor $\Delta_t$ and forward target $Y_{t+h}$ are both constructed from `GSPC.INDX` daily log returns $r_t = \ln(P_t/P_{t-1})$. $\Delta_t$ is a momentum/reversal crossover gap between a short and a long trailing rolling average, following the moving-average crossover construction of Guevara, Bulavs, and Linares (2026, §6.2), computed one-sidedly (trailing only, no lookahead):

$$\Delta_t \;=\; \overline{r}_t^{(5)} - \overline{r}_t^{(20)}, \qquad \overline{r}_t^{(n)} = \frac{1}{n}\sum_{k=0}^{n-1} r_{t-k} \tag{2}$$

The forward target, $h = 5$ trading days ahead, is the compounded log return $Y_{t+h} = \ln(P_{t+h}/P_t)$. The conditional distribution of $Y_{t+h}$ given $\Delta_t$ is modeled as a GAMLSS with the Johnson’s $S_U$ (JSU) distribution family for its four parameters:

$$Y_{t+h} \mid \Delta_t \;\sim\; \text{JSU}(\mu(\Delta_t), \sigma(\Delta_t), \nu, \tau), \qquad \mu \sim \text{pb}(\Delta_t), \;\; \log\sigma \sim \Delta_t, \;\; \nu \sim 1, \;\; \log\tau \sim 1 \tag{3}$$

JSU was fixed in advance of fitting, on grounds independent of this specific training sample: JSU ranked among the competitive heavy-tailed candidate families for DAX log-returns in a GAMLSS demonstration by Rigby, Stasinopoulos, Heller, and De Bastiani (2020, §4.6)—alongside the generalized-t family selected there—and on the well-established fat-tailed, mildly negatively-skewed stylized facts of equity returns generally. Fit on the training subset only ($n = 7{,}255$): the $\mu$-equation’s smoothed $\Delta_t$ term is significantly negative (a reversal effect: strong recent momentum predicts a lower expected forward return), and the $\sigma$-equation’s $\Delta_t$ coefficient is also significantly negative (tighter dispersion follows higher $\Delta_t$). Because the two effects push the resulting entry probability in opposite directions, its shape was mapped directly on a fine grid rather than inferred from coefficient signs: $p_t(\Delta_t)$ is non-monotonic, falling steeply from strongly negative $\Delta_t$, flattening, and rising slowly again at the extreme positive tail—the latter rise judged, on sparsity-of-support grounds, a likely smoother-extrapolation artifact rather than a second genuine effect (and confirmed, by direct re-simulation of Strategy A’s realized holdout entries, to contribute none of the 175 realized trades).

The entry probability is the model’s estimate that the forward return clears a fixed, cost-based breakeven threshold $\epsilon$:

$$p_t = P(Y_{t+h} > \ln(1 + \epsilon) \mid \Delta_t) = 1 - F_{\text{JSU}}(\ln(1 + \epsilon); \hat{\mu}(\Delta_t), \hat{\sigma}(\Delta_t), \hat{\nu}, \hat{\tau}) \tag{4}$$

with $\epsilon$ computed once, in advance, rather than re-derived per trade: the exact round-trip cost of a given trade depends on $V$ at the moment of sale—i.e. on $t + h$’s price, which is precisely what the entry decision at $t$ does not yet know. A representative position is formed instead by applying the same whole-share, $10,000-starting-capital construction (Section 4.3) to the holdout’s first `SPY.US` price, giving $q_0 = 22$ shares and $V_0 = \$9{,}648.11$; $\epsilon$ is this position’s round-trip cost under the Section 4.4 cost model, $\epsilon = \left(TC^{buy}(q_0, V_0) + TC^{sell}(q_0, V_0)\right)/V_0 = 0.02279\%$—a fixed stand-in cost used only to define the entry rule, distinct from the exact, trade-specific $TC^{sell}$ applied to every realized trade’s actual exit value in the backtest accounting itself (Sections 4.4 and 5.1). The entry threshold $P_{\text{THRESHOLD}}$ is calibrated as the median of $p_t$ on the training subset itself—fully holdout-blind—giving $P_{\text{THRESHOLD}} = 0.5686$; an initial, uncalibrated $P_{\text{THRESHOLD}} = 0.5$ had produced $p_t > 0.5$ on 100% of eligible holdout days, mechanically collapsing the rule to continuous exposure. Position management: exactly one position at a time, held for the full $h = 5$ days with no early exit once entered, re-checked for a new entry on the same day a position exits. Any position’s entry and exit is placed as a market order.

## 4.2 Random-strategy null baseline (Strategy B)

Identical trading mechanics to Strategy A, but the entry decision on each eligible day while flat is an independent draw $D_i \sim \text{Bernoulli}(\hat{p})$, carrying no $\Delta_t$ information whatsoever. $\hat{p}$ (`random_rate`) is calibrated, to avoid lookahead bias, from Strategy A’s own state machine re-run over the training period—not the holdout: $\hat{p} = n^{\text{A}}_{\text{training trades}}/n_{\text{eligible training days}} = 970/7{,}250 = 0.1338$ (7,250 rather than the full 7,255 training rows of Table 1, since the final 5 days cannot form the $h = 5$-day-ahead forward target within the training sample). An earlier version of this calibration had instead used Strategy A’s holdout-realized trade count, which requires already knowing the full holdout outcome and so leaks future information into the supposedly uninformed baseline; the fix mirrors exactly how $P_{\text{THRESHOLD}}$ itself is calibrated. The random-number generator is seeded ($\text{seed} = 42$) purely for reproducibility of this one reported run; a different seed would realize a different sequence of entries and could plausibly produce a materially different final outcome—this single seeded draw should be read as one realization, not an expectation (Section 6.4).

## 4.3 Buy-and-hold reference (Strategy C)

A single purchase of $q_{bh} = \lfloor \$10{,}000/P_0 \rfloor$ whole shares of `SPY.US` at the holdout’s first price, placed as a market order, held throughout with no further trading and no sell-side cost ever charged within the holdout window. This is the passive comparator against which both active strategies are judged, and the fixed reference $V_{\mathrm{C}}$ against which every $W_i^X(s)$ is measured.

## 4.4 Cost model

All three strategies use real IBKR Fixed-plan commission formulas, for $q$ shares traded at value $V$:

$$
\begin{gathered}
\text{commission}(q, V) = \min(\max(0.005q,\ 1.00),\ 0.01V), \\
TC^{buy} = \text{commission} + 0.000003q, \\
TC^{sell} = \text{commission} + 0.0000206V + 0.000003q
\end{gathered}
\tag{5}
$$

(the regulatory transaction fee was zero at the time of calibration, a fee holiday then in effect). Whole-share trading—not fractional—is deliberately retained, so that the realistic “uninvested residual cash” mechanic is modeled rather than abstracted away.

## 4.5 FDA-beta regression design

These regressions are fit over the $i = 1, \ldots, n$ reference-relative performance paths constructed in Section 3.4, one path per non-overlapping window of $W = 20$ trading days—approximately one calendar trading month, and, incidentally, roughly four times the $h = 5$-day holding horizon of a single GAMLSS-strategy trade (Section 4.1). The path sample size follows directly from the holdout length: $n = \lfloor 1254/20 \rfloor = 62$ complete windows, with the holdout’s final 14 trading days unused because they cannot form a full window.

This fixed-window construction is a design choice, not the only one available. An alternative, standard in walk-forward portfolio backtesting (Cajas 2025, §15.1), draws the path sample instead from the sequence of out-of-sample holding windows produced by repeatedly re-estimating (or re-optimizing) the strategy on a rolling or expanding training window and evaluating it only on the holding period that follows each re-estimation—windows whose boundaries are set by the re-estimation schedule rather than by a fixed calendar length, and whose number and conditions vary with the strategy’s own rebalancing rule. This paper instead fits the GAMLSS model once, strictly on the training period (Section 3.2), and cuts the entire untouched five-year holdout into fixed-length calendar windows after the fact—a design that keeps every path’s estimation period identical and isolates the window-construction choice from the model-refresh schedule, at the cost of not reflecting how a strategy’s own live re-optimization cadence would actually segment real trading.

Both regressions below are fit twice, once for $X = \mathrm{A}$ and once for $X = \mathrm{B}$, against an identical regressor in each case—the mechanism by which Strategy A and Strategy B are compared throughout, without ever fitting $D^{\mathrm{AB}}$ independently.

**FoSR—function-on-scalar regression**

$$W_i^X(s) = \beta_0^X(s) + \beta_1^X(s)\, Z_i + \varepsilon_i^X(s), \qquad s \in [0, S],\ X \in \{\mathrm{A}, \mathrm{B}\} \tag{6}$$

Response: the whole-window curve $W_i^X(s)$. Regressor $Z_i = \mathrm{MaxDD}\big(V_C(t_i : t_i + S)\big)$, the reference’s own maximum drawdown over that same window—identical for both fits, describing market conditions rather than either strategy’s own trading decisions. $\beta_1^X(s)$ answers, at each horizon $s$, how much a unit of reference drawdown shifts strategy $X$’s reference-relative performance.

**SoFR—scalar-on-function regression**

$$Y_i^X = \alpha^X + \int_0^S X_i(u)\, \beta^X(u)\, du + \varepsilon_i^X, \qquad X \in \{\mathrm{A}, \mathrm{B}\} \tag{7}$$

Response: $Y_i^X = W_i^X(S)$, the window’s end value. Regressor curve $X_i(s) = \widetilde{W}_i^{\mathrm{C}}(s) = \ln\big(V_{\mathrm{C}}(t_i + s)/V_{\mathrm{C}}(t_i)\big)$, the reference’s own cumulative, re-based-to-zero path over the same window—identical for both fits. The end value was chosen, among a wider menu of possible scalar summaries (worst point, beat indicator, relative drawdown, shortfall area, time of the minimum), because it needs no interior cut point and, critically, because it is a linear functional of the path—the property on which the free A-vs-B subtraction below depends.

**The free A-vs-B comparison**

Because both fits (FoSR and SoFR alike) use the identical regressor for $A$ and $B$, and because least-squares estimation against a fixed basis is linear in the response, the paired-difference coefficient function is recovered by direct subtraction:

$$\hat{\gamma}_{\mathrm{FoSR}}(s) = \hat{\beta}_1^{\mathrm{A}}(s) - \hat{\beta}_1^{\mathrm{B}}(s), \qquad \hat{\gamma}_{\mathrm{SoFR}}(s) = \hat{\beta}^{\mathrm{A}}(s) - \hat{\beta}^{\mathrm{B}}(s) \tag{8}$$

exactly when both fits also share the same fixed spline basis and smoothing penalty, not independently re-selected per response. This condition is enforced by fitting A and B independently via restricted maximum likelihood (REML; Wood 2011) first (as a diagnostic), then refitting both with a shared smoothing parameter—the elementwise geometric mean of the two independent estimates, following the general smooth-model selection approach of Wood, Pya and Säfken (2016). Both regressions use a P-spline basis with a fixed dimension of $k' = 10$ basis functions per smooth term, identical for $\mathrm{A}$ and $\mathrm{B}$.

### Path-based summary numbers

For any fitted coefficient curve $f$ on $[0, S]$, two complementary scalars are reported:

$$\overline{f} = \frac{1}{S}\int_0^S f(s)\,ds \qquad\qquad \mathrm{rms}(f) = \sqrt{\frac{1}{S}\int_0^S f(s)^2\,ds} \tag{9}$$

The signed mean $\overline{f}$ is directly comparable across $A$, $B$, and $\gamma_{\mathrm{FoSR/SoFR}} = \overline{\beta}^{\mathrm{A}} - \overline{\beta}^{\mathrm{B}}$, but can be misleadingly small for a sign-changing curve. $\mathrm{rms}(f)$ cannot be hidden by sign-cancellation and is the number to read when the question is “which curve is more reactive overall,” not “which direction, on net.” Both integrals use the same trapezoidal quadrature already used elsewhere in the pipeline.

### FoFR—noted, not fit

Function-on-function regression, $W_i^X(s) = \beta_0^X(s) + \int_0^S X_i(u)\beta^X(u, s)\,du + \varepsilon_i^X(s)$, is the formal generalization unifying FoSR and SoFR—its own slices reduce exactly to each. It is presented here conceptually rather than estimated: a two-dimensional coefficient surface $\beta(u, s)$ needs substantially more blocks than the 62 available here to estimate stably, and attempting it on this sample would risk an unstable result that undercuts rather than strengthens the demonstration. A concrete path to making it estimable later is a higher-block-count design (e.g. hourly windows).

### Other predictors and responses: the same two base paths, more broadly

To situate these choices within a broader design space, it helps to name two general building blocks each window supplies: a reference path $R_i(s)$—the value (NLV), at within-window time $s \in [0, S]$, of whatever series is being held fixed against (not necessarily an ETF or index)—and a strategy path $E_i^X(s)$, strategy $X$’s own value (NLV) at the same within-window time. In this paper, $R_i(s) = V_C(t_i + s)$ (the buy-and-hold reference’s NLV) and $E_i^X(s) = V_X(t_i + s)$ (strategy $X$’s own NLV), and everything used in Section 4.5 is a transform of these two: the SoFR regressor $X_i(s) = \ln\left(R_i(s)/R_i(0)\right)$, the FoSR/FoFR response $W_i^X(s) = \ln\left(E_i^X(s)/E_i^X(0)\right) - X_i(s)$, the SoFR response $Y_i^X = W_i^X(S)$, and the FoSR predictor $Z_i = \mathrm{MaxDD}\left(R_i(0\!:\!S)\right)$. The table below (Table 3) lists, for each variable (first column) applied in regressions, the general definition (second column), based on the reference path and strategy path, that this paper actually uses, alongside four further candidates (third column) that could each take its place in the very same regression slot—illustrative substitutes, not exhaustive, and none beyond the paper’s own choices is estimated here.

**Table 3** FoSR/SoFR/FoFR variable definitions, with candidate alternatives

| **Variable** | **This paper’s choice** | **Four other candidates (examples)** |
| --- | --- | --- |
| $Z_i$ (scalar predictor, FoSR) | $\mathrm{MaxDD}\big(R_i(0{:}S)\big)$ | 1) regime label (bull/bear, high/low volatility); 2) trailing reference return (pre-anchor); 3) realized/implied volatility, e.g. VIX level; 4) in-sample Sharpe ratio of strategy $X$ |
| $X_i(s)$ (functional predictor, SoFR, FoFR) | $\ln\big(R_i(s)/R_i(0)\big)$ | 1) reference’s volatility path; 2) VIX path (external, not derived from $R_i(s)$ or $E_i^X(s)$, on $[0,S]$); 3) strategy’s own relative path $W_{i-1}^X(s)$, on $[0,S]$, from the previous window; 4) reference’s running drawdown curve, $\mathrm{DD}_{R_i}(s) = \max_{v\in[0,s]} R_i(v) - R_i(s)$ on $[0,S]$, whose own maximum is $Z_i$ |
| $W_i^X(s)$ (functional response, FoSR, FoFR) | $\ln\left(E_i^X(s)/E_i^X(0)\right) - X_i(s)$ | 1) tail-segment response $W_i^X(s+h) - W_i^X(s)$ on $[s,S]$, $h \in [0,S-s)$; 2) interior-segment response on $[s,v]$, that is $h \in [0,v-s)$; 3) paired-difference path $W_i^A(s) - W_i^B(s)$ fit directly as its own response; 4) arithmetic (non-log) relative path, $E_i^X(s)/E_i^X(0) - R_i(s)/R_i(0)$ |
| $Y_i^X$ (scalar response, SoFR) | $W_i^X(S)$ | 1) worst point $\min_s W_i^X(s)$; 2) time of the minimum $\arg\min_s W_i^X(s)$; 3) shortfall area $\int_0^S \left(-W_i^X(s)\right)_+ ds$; 4) mean level $\frac{1}{S}\int_0^S W_i^X(s)\,ds$ |

# 5. Results

## 5.1 Backtest outcome

**Table 4** Realized backtest outcome over the holdout: trade count and final NLV by strategy

| Strategy | Trades (holdout) | Final NLV |
| --- | --- | --- |
| A | 175 | $13,142.40 |
| B | 118 | $18,645.63 |
| C | — | $16,415.29 |

**Figure 3** NLV paths over the five-year holdout

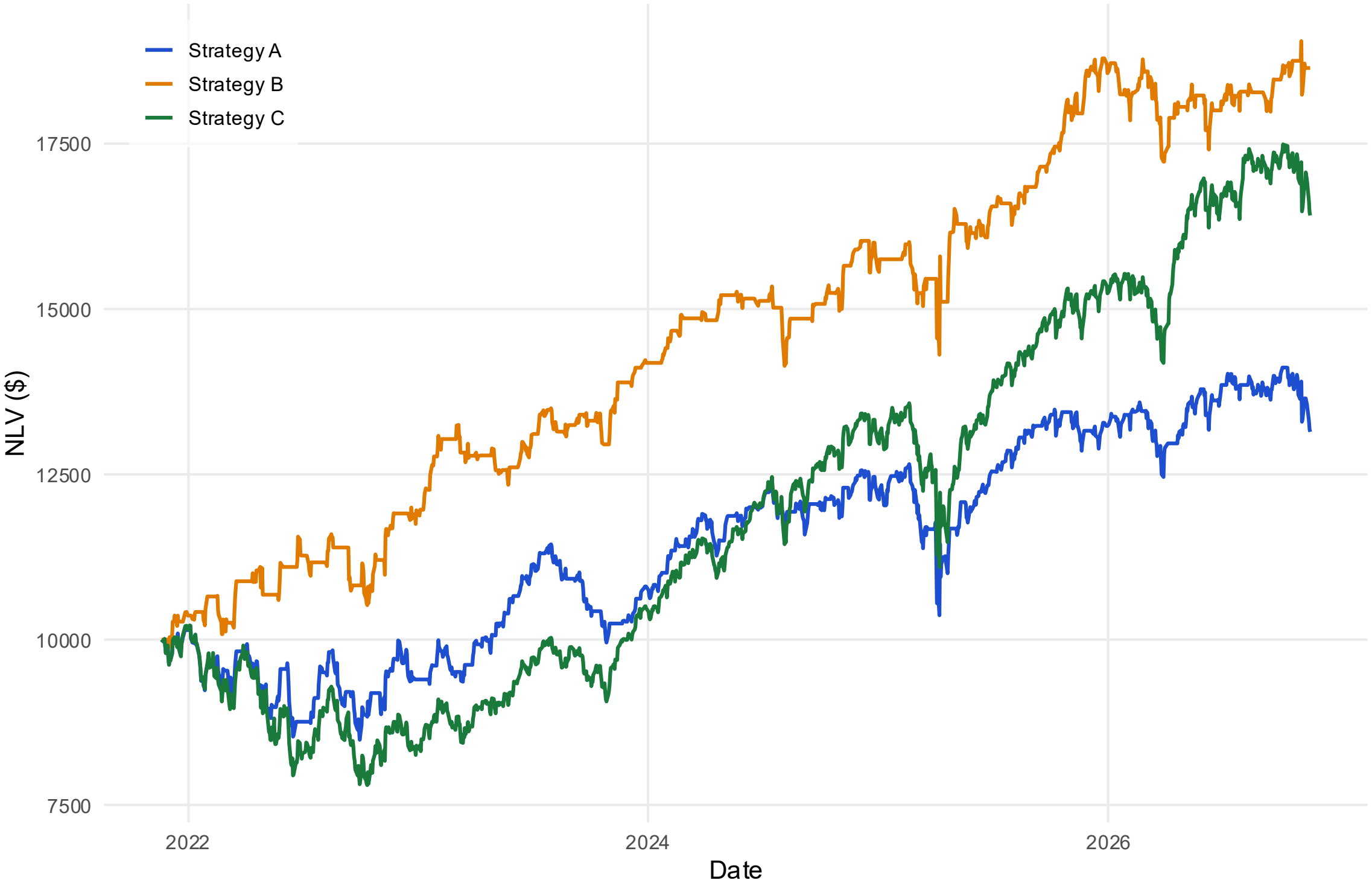

Over this particular holdout and this particular seeded draw (Table 4), the uninformed Random baseline ended ahead of both the GAMLSS-strategy and buy-and-hold, while the GAMLSS-strategy trailed both (Figure 3). This single realized ranking is not itself the paper’s finding; it is the raw material the FDA-beta regressions below analyze for how the three paths relate to one another and to the reference, not merely which ended highest.

## 5.2 FoSR results

Across the 62 windows, the reference’s own within-window maximum drawdown ranges from 0.71% to 13.04% (mean 3.60%, sd 2.77%). Both $\hat{\beta}_1^{\mathrm{A}}(s)$ and $\hat{\beta}_1^{\mathrm{B}}(s)$ are positive almost everywhere and rise across the window—mechanically unsurprising, since both active strategies spend part of each window flat, so a bad reference stretch tends to leave them relatively ahead. The contrast is in magnitude: $\hat{\beta}_1^{\mathrm{A}}(s)$ climbs gently from 0.019 to 0.280; $\hat{\beta}_1^{\mathrm{B}}(s)$ climbs nearly three times as steeply, from about −0.034 to 0.750 (Figure 4).

**Figure 4** FoSR’s betas, with ±1.96 SE bands

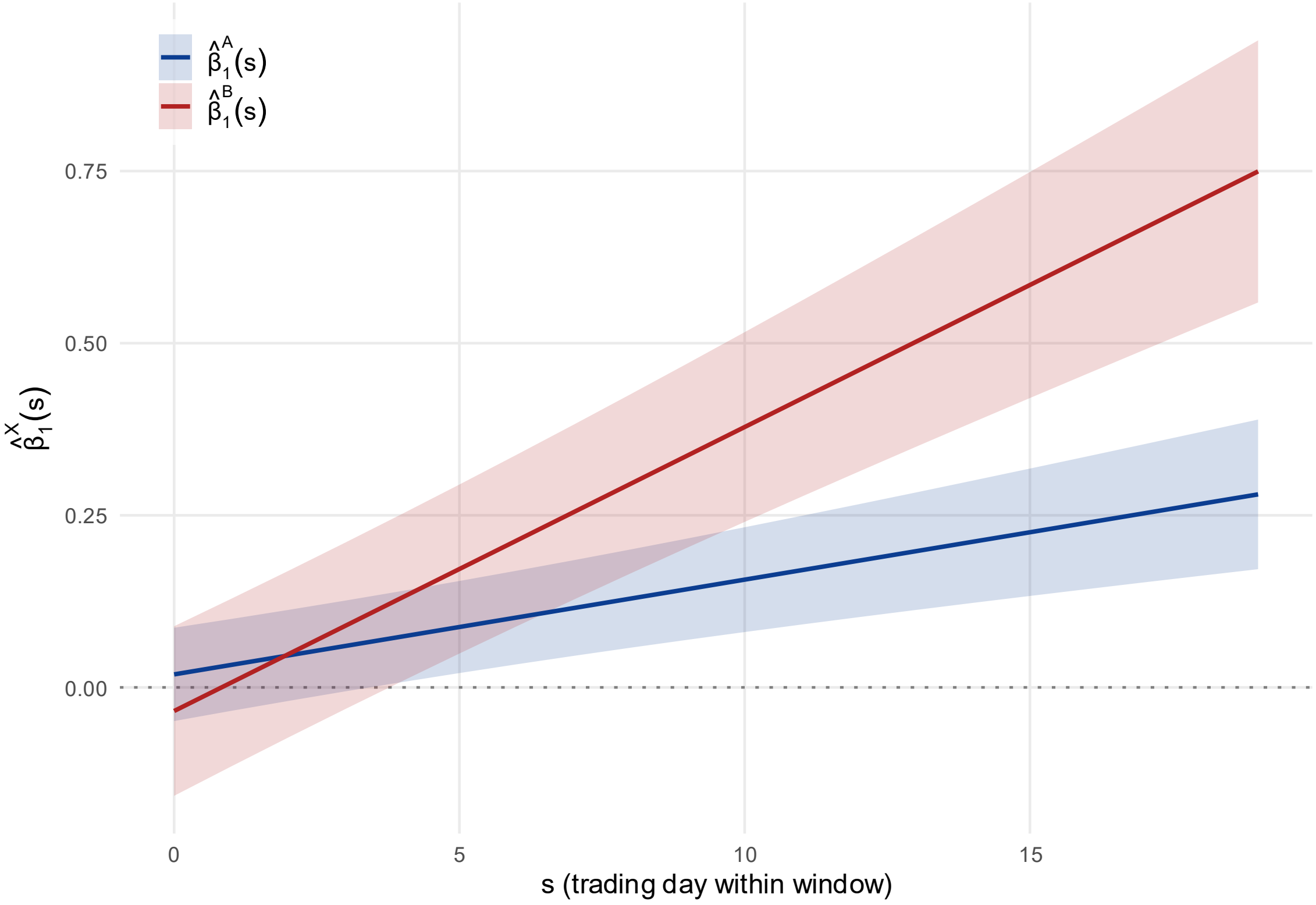

The derived $\hat{\gamma}_{\mathrm{FoSR}}(s) = \hat{\beta}_1^{\mathrm{A}}(s) - \hat{\beta}_1^{\mathrm{B}}(s)$ starts just above zero at $s = 0$ $(+0.053)$ and falls monotonically to $-0.469$ by $s = 19$—only 2 of the 20 grid points are positive. At the very start of a window the two strategies’ drawdown-sensitivity is roughly tied; by the window’s close, Random’s performance is dramatically more exposed to reference-drawdown severity than GAMLSS’s (Figure 5).

**Figure 5** Derived difference between FoSR’s betas

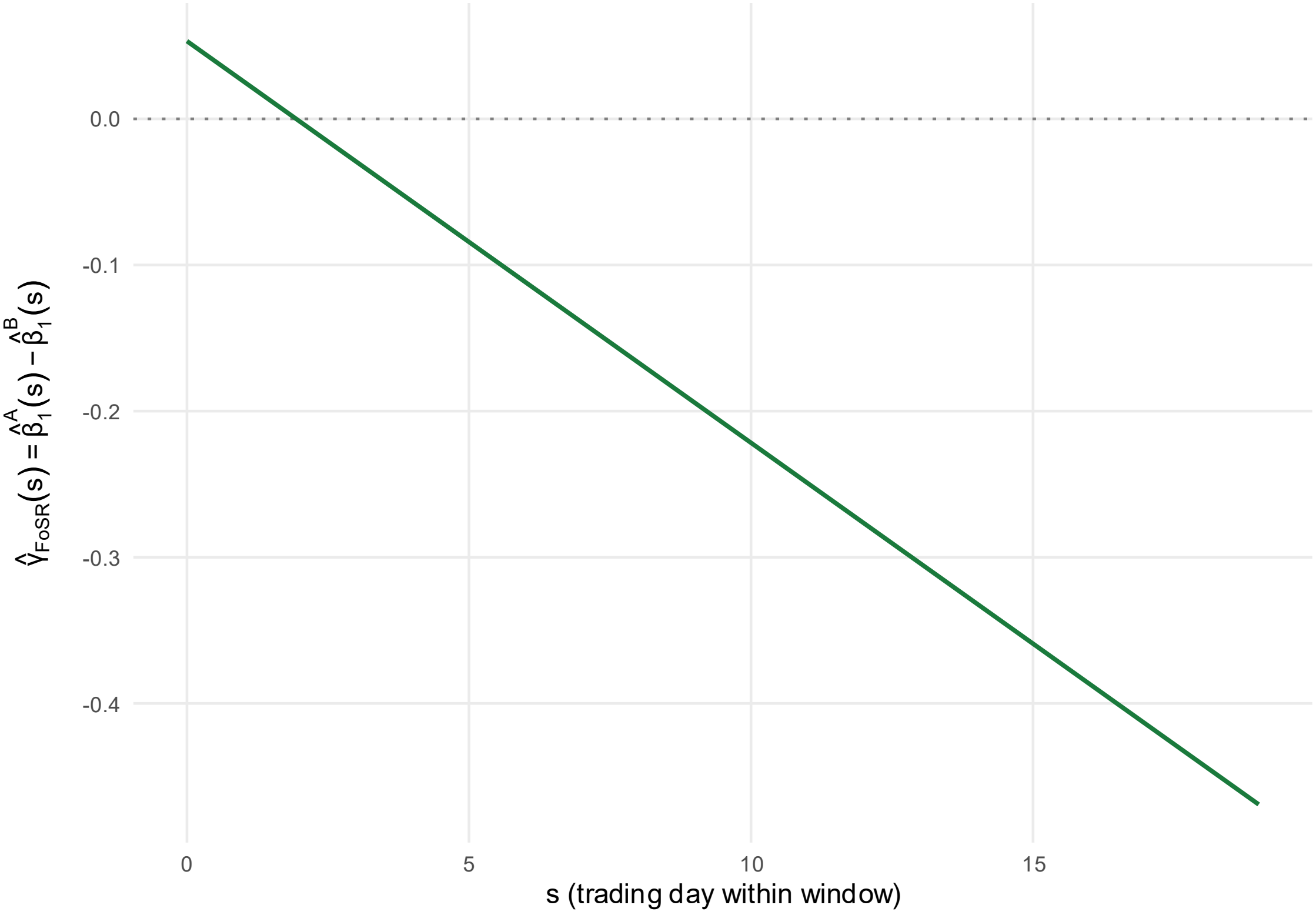

## 5.3 SoFR results

$\hat{\alpha}^{\mathrm{A}} = -0.18\%$, $\hat{\alpha}^{\mathrm{B}} = +0.62\%$—both small, so neither strategy shows a large baseline edge once the reference’s own path is accounted for. Both $\hat{\beta}^{\mathrm{A}}(s)$ and $\hat{\beta}^{\mathrm{B}}(s)$ share a hump-then-decline shape (mildly positive near mid-window, negative toward the close), but again differ sharply in amplitude: $\hat{\beta}^{\mathrm{B}}(s)$ swings from $-0.269$ to $+0.049$, versus $\hat{\beta}^{\mathrm{A}}(s)$’s $-0.103$ to $+0.012$ (Figure 6).

**Figure 6** SoFR’s betas, with ±1.96 SE bands

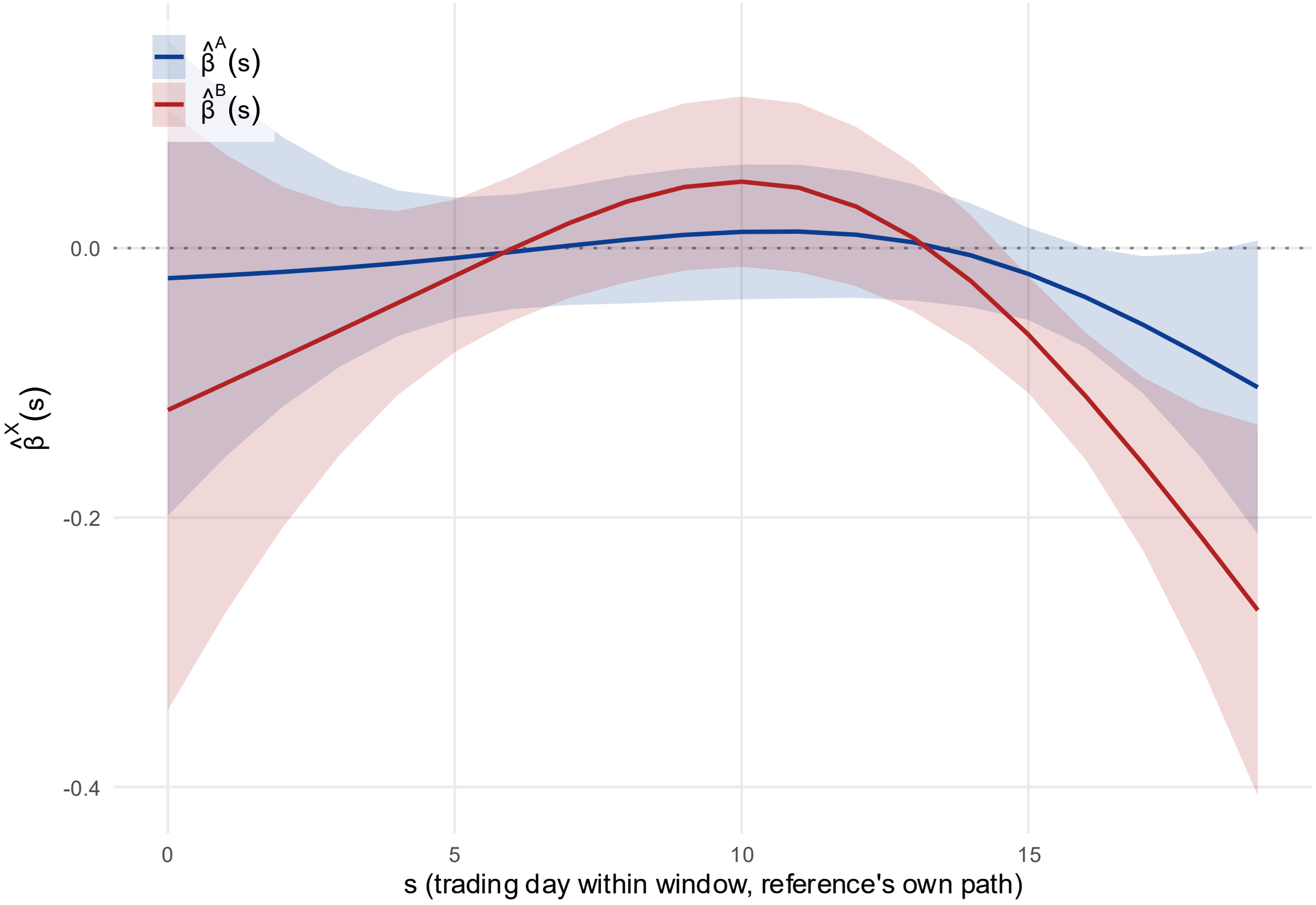

The derived $\hat{\gamma}_{\mathrm{SoFR}}(s) = \hat{\beta}^{\mathrm{A}}(s) - \hat{\beta}^{\mathrm{B}}(s)$ is U-shaped: positive at both ends of the window ($+0.098$ at $s = 0$, rising to $+0.165$ at $s = 19$), dipping mildly negative only around $s \approx 8$–$11$. 12 of 20 grid points are positive (Figure 7).

**Figure 7** Derived difference between SoFR’s betas

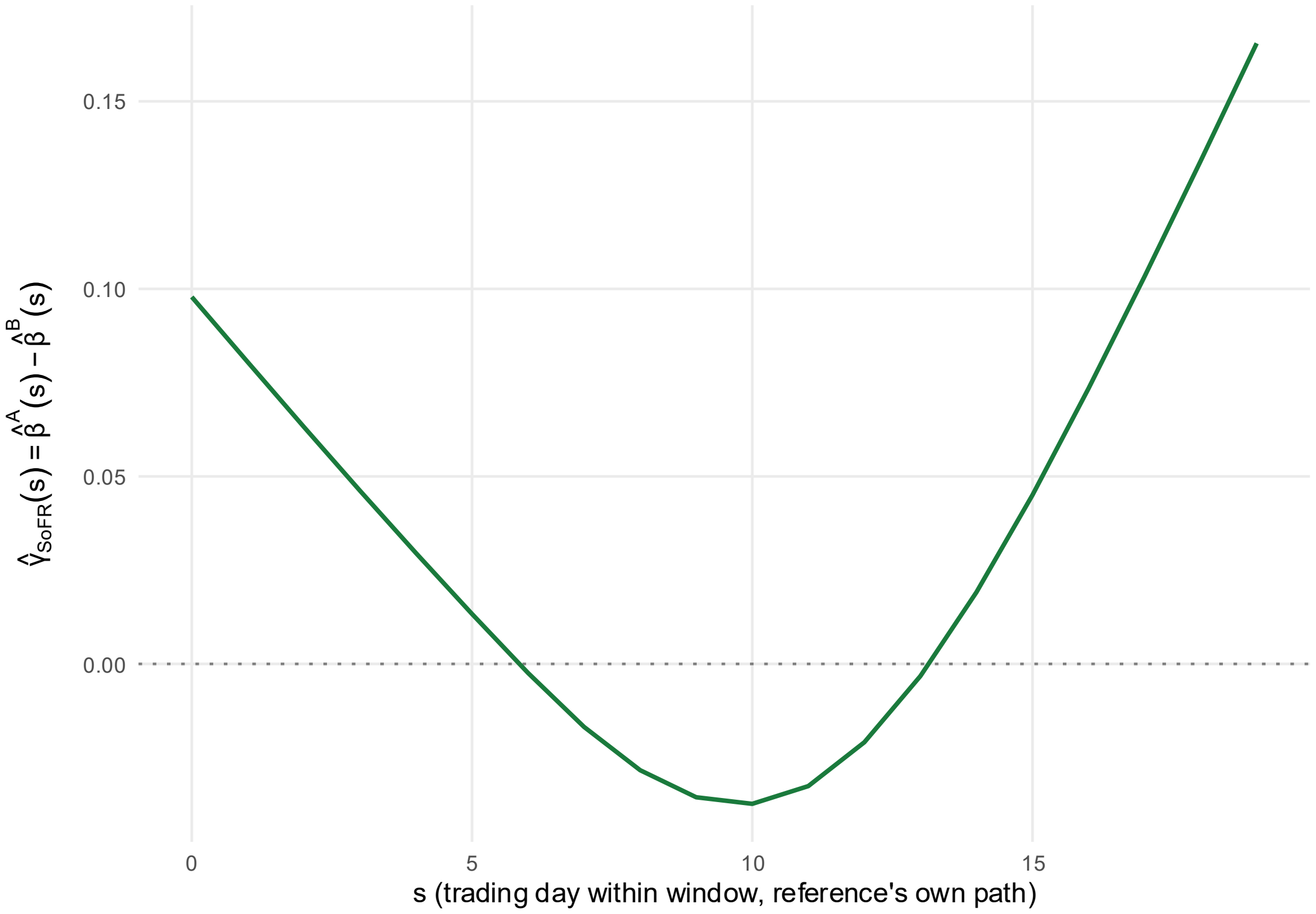

## 5.4 Path-based summary numbers

**Table 5** Path-based summary statistics under FoSR and SoFR

| **Quantity** | **FoSR ($s$)** | **SoFR ($s$)** |
| --- | --- | --- |
| $\overline{\beta}^{\mathrm{A}}$ | 0.14962 | −0.01464 |
| $\mathrm{rms}(\beta^{\mathrm{A}})$ | 0.16768 | 0.03125 |
| $\overline{\beta}^{\mathrm{B}}$ | 0.35756 | −0.04424 |
| $\mathrm{rms}(\beta^{\mathrm{B}})$ | 0.42348 | 0.09262 |
| $\overline{\gamma}_{\mathrm{FoSR/SoFR}}$ | −0.20794 | 0.02960 |
| $\mathrm{rms}(\gamma_{\mathrm{FoSR/SoFR}})$ | 0.25710 | 0.06234 |

Note: Read down a column, never across—FoSR and SoFR coefficient curves are in different units, so only the $A$/$B$/$\gamma$ rows within one column are comparable to each other.

Four independent ratios—rms and signed-mean, FoSR and SoFR—all land in the same 2.4–$3.0\times$ range for how much more reactive Strategy B is than Strategy A (Table 5). This is the paper’s single clearest, number-backed finding. FoSR’s $\gamma_{\mathrm{FoSR}}$ mean and rms are close in magnitude (ratio $\approx 1.24$), consistent with its curve being almost entirely one-signed, so the signed mean $-0.208$ is itself a fair summary. SoFR’s $\gamma_{\mathrm{SoFR}}$ is the opposite case: the mean ($+0.030$) is less than half the rms ($0.062$), because the U-shaped curve’s positive and negative stretches partly cancel in the integral—here $\mathrm{rms} = 0.062$ is the more honest single number for the strategy contrast.

## 5.5 Diagnostics

Both regressions were checked, against the shared-smoothing-parameter fits actually used for the reported results, for basis-dimension adequacy, residual structure, and (for SoFR, where each window contributes a single scalar residual) Cook’s distance. For both FoSR fits, effective degrees of freedom sit far below the basis dimension $k'$ (the number of spline coefficients allotted to a term before penalization—fixed at 10 P-spline basis functions per term, shared across both strategies per Section 4) in every term—no basis-dimension problem. `mgcv::gam.check()`’s own diagnostic plot fails on the `refund::pffr()` fits (Goldsmith et al. 2026) (a known package-internal incompatibility between `pffr()`’s residual/fitted methods and the plotting code); the basis-adequacy table itself, computed via the lower-level `mgcv::k.check()`, was recovered and is unaffected. A small, asymmetric leftover mean-residual bias is present in both FoSR fits (comparable in raw magnitude for $A$ and $\mathrm{B}$, but only $A$'s fit registers it as a significant $k$-index test—Strategy B’s noisier residual variance likely reduces that test’s power there, a known sensitivity of the $k$-index diagnostic beyond simple basis inadequacy); pooled Shapiro-Wilk normality tests are uninformative by construction given within-curve correlation across grid points, not a specification failure. For SoFR, Shapiro-Wilk is a genuine, informative test (one residual per window) and passes cleanly for both $\mathrm{A}$ ($p = 0.124$) and $\mathrm{B}$ ($p = 0.322$). SoFR’s Cook’s-distance flags—windows $\{7,13,25,35,55\}$ for $\mathrm{A}$, $\{6,7,43,55\}$ for $\mathrm{B}$—partially reproduce, through a completely independent diagnostic, the same windows already flagged as shape outliers in the Section 3.5 functional boxplots (windows 7 and 35 for $W^{\mathrm{A}}$; windows 6 and 43 for the reference path $\widetilde{W}^{\mathrm{C}}$)—a reassuring consistency check rather than a concern. None of these diagnostics overturn the direction of the $\mathrm{A}$-vs-$\mathrm{B}$ contrast reported above.

# 6. Discussion

## 6.1 Main finding

Strategy A’s reference-relative performance is consistently the more insulated of the two active strategies from the reference’s own behavior—both from how severe the reference’s within-window drawdown is (FoSR) and from the shape of the reference’s within-window path more generally (SoFR)—and this insulation is large enough to show up as a 2.4–3.0$\times$ gap in reactivity across two entirely different summary statistics and two entirely different regressions. This directly supports the paper’s stated aim: that a path-based functional-regression comparison can recover a strategy contrast invisible to endpoint statistics, since Section 5.1’s own endpoint comparison (Random ahead of both GAMLSS and buy-and-hold) says nothing at all about which strategy is more reactive to reference conditions.

## 6.2 Relation to the literature

This reading extends, rather than contradicts, the market-timing literature’s own logic. Henriksson and Merton’s (1981) separate-slope test already distinguishes a manager’s up-market from down-market sensitivity as two scalars; this paper’s $\beta_1^X(s)$ curve can be read as that same idea continuously resolved over the within-window horizon rather than collapsed into two regimes. Similarly, where Kliger and Gurevich’s (2014) event-study cumulative abnormal return is averaged point by point across many independent events, this paper’s FoSR/SoFR design instead fits a joint regression across windows, with the reference’s own drawdown or path shape as the explanatory variable rather than calendar time since an event—a genuinely different estimand, but one built on the same horizon-resolved instinct.

## 6.3 Alternative interpretation

A higher reactivity to reference conditions is not, by itself, evidence of worse risk-adjusted performance: it could equally reflect Strategy B’s (Random’s) greater variability generally (already visible in its wider end-value range, $-6.81\%$ to $+8.76\%$, against Strategy A’s $-6.03\%$ to $+4.26\%$) rather than a reference-specific vulnerability. The paper’s own realized outcome—Random finishing ahead of both GAMLSS and buy-and-hold over this particular holdout—is a useful caution against over-reading “more insulated” as “better”: insulation from reference conditions and absolute return are distinct properties, and this paper’s regressions speak only to the former.

### 6.4 Limitations

Three limitations bound how much weight these specific numbers should carry, stated here as boundary conditions rather than apologies. First, $n = 62$ windows is a modest sample against a 10-dimensional P-spline basis per coefficient curve; confidence bands are visibly wide in both figures, and in several stretches include zero even where the point estimate is large—the direction of the contrast is consistent across both regressions, but individual point values should not be over-read. Second, the shared-smoothing-parameter discipline required for the free $A$-vs-$B$ subtraction is not neutral: it makes Strategy B’s curves smoother, and Strategy A’s slightly less smooth, than either would be under its own unconstrained REML fit—the qualitative contrast held up under this constraint, but the comparison is not between two unconstrained fits. Third, and specific to Strategy B, the reported Random-strategy outcome is one seeded draw, not its expected behavior over the full range of possible Bernoulli realizations at the same calibrated rate; a Monte Carlo comparison across many seeds—not yet built—is the natural next check before treating this run’s particular ranking as informative about the Random strategy’s typical behavior.

### 6.5 What this does and does not claim

This paper does not claim that the GAMLSS-strategy possesses validated trading skill, nor that its underperformance against buy-and-hold in this one holdout (concentrated, as already documented in the project’s own methodology record, almost entirely in a persistent 2025–2026 rally during which a reversal-based rule structurally sits out) reflects anything beyond this specific sample. What it does claim is narrower and, we think, more durable: that the FoSR/SoFR path-comparison apparatus is estimable on real data, produces coefficient curves that pass the diagnostics expected of them, and recovers a strategy functional contrast that endpoint statistics (e.g., a cumulative return, a Sharpe ratio, a maximum drawdown) cannot see at all.

## 7. Conclusion

This paper establishes that comparing investment strategies’ whole backtest-performance paths, rather than their endpoint scalars—point estimates of performance measures, or even random variables built around them—is both estimable and informative, using function-on-scalar and scalar-on-function regression on real, out-of-sample data, within a framework whose formal generalization, function-on-function regression, is unified here conceptually but not itself estimated. Such an FDA-based approach is, in principle, applicable to any set of competing strategies, since each one generates its own net-liquidation-value path over the holdout period—the only primitive object the method requires.

As to strategy signal generation, the contribution is deliberately scoped to this demonstration—though not entirely: the GAMLSS-based entry rule proposed for Strategy A is itself a novel, first-pass model-based construction, assembled for this paper rather than adopted from an existing study. No claim is made, however, that either active strategy has discovered genuine trading skill, and the construction is presented explicitly as a first-pass, extensible template—a fixed distributional family, a single regressor, a holdout-blind threshold, a small illustrative strategy set—rather than a finished system. Although a side issue in this paper, GAMLSS-based strategy signal generation itself deserves more attention in its own right, offering noticeably more room for maneuver than exploited here—both in the entry/exit rules themselves and in moving from the market orders used throughout this demonstration to limit orders.

Three extensions follow directly from the FDA-based construction documented above. The one most directly implied by the paper’s own design is to treat the predictor/response pairs used here as one choice among those already catalogued in Table 3: refitting FoSR and SoFR against the listed alternatives, and, going beyond a single pair, fitting FoFR itself across several such pairs at once—or, just as important, proposing pairs not listed there at all, chosen specifically for the information a given comparison is meant to extract from the window paths, rather than treating the paper’s own choices as a default. A second extension is to develop further path-based summary measures, beyond the mean and rms already reported, as additional informative characteristics of the fitted coefficient curves themselves. A third is a higher-block-count (for example hourly) redesign—valuable not only for the larger sample it would give the function-on-function regression noted above, but for the substantive questions intraday frequency itself raises for strategies built to operate at that horizon.

## Acknowledgements and declarations of interest

All analyses were conducted in R (R Core Team 2025), using the `gamlss` (Rigby and Stasinopoulos 2005), `refund` (Goldsmith et al. 2026), `mgcv` (Wood 2011, 2017; Wood, Pya and Säfken 2016), and `fdaoutlier` (Ojo, Lillo and Fernandez Anta 2023) packages. Market data were obtained from EODHD.com under a data-access arrangement specific to the author.

The author declares no conflicts of interest and no external funding for this work.

The author used Claude (Anthropic) to assist in writing the R scripts used for data acquisition, data cleaning, and statistical calculations, and to assist in editing and polishing the text of the article. The author takes full responsibility for the content of the article, including the parts of the analysis developed with the assistance of this tool, and bears sole responsibility for any breach of publication-ethics standards.

## References

Ammann, K., Adam, T., & Koslik, J.-O. (2026). *Non-homogeneous Markov-switching generalized additive models for location, scale, and shape*. arXiv:2601.03760.

Bacon, C. R. (2023). *Practical portfolio performance measurement and attribution* (3rd ed.). Wiley. https://doi.org/10.1002/9781119831976

Bailey, D. H., & López de Prado, M. (2014). The deflated Sharpe ratio: Correcting for selection bias, backtest overfitting and non-normality. *Journal of Portfolio Management, 40*(5), 94–107. https://doi.org/10.3905/jpm.2014.40.5.094

Benko, M. (2006). *Functional data analysis with applications in finance* [Doctoral dissertation, Humboldt-Universität zu Berlin].

Beyaztaş, U., Ji, K., Shang, H. L., & Wu, E. (2025). Stock return prediction based on a functional capital asset pricing model. *Journal of Forecasting, 44*(6), 2017–2036. https://doi.org/10.1002/for.3282

Brockhaus, S., Fuest, A., Mayr, A., & Greven, S. (2018). Signal regression models for location, scale and shape with an application to stock returns. *Journal of the Royal Statistical Society: Series C (Applied Statistics), 67*(3), 665–686. https://doi.org/10.1111/rssc.12252

Cajas, D. (2025). *Advanced portfolio optimization: A cutting-edge quantitative approach*. Springer. https://doi.org/10.1007/978-3-031-84304-4

Caldeira, J. F., Gupta, R., & Torrent, H. S. (2020). Forecasting U.S. aggregate stock market excess return: Do functional data analysis add economic value? *Mathematics, 8*(11), Article 2042. https://doi.org/10.3390/math8112042

Crainiceanu, C. M., Goldsmith, J., Leroux, A., & Cui, E. (2024). *Functional data analysis with R*. CRC Press. https://doi.org/10.1201/9781003278726

EODHD APIs. (n.d.). End-Of-Day Historical Data API documentation.

Fama, E. F. (1972). Components of investment performance. *Journal of Finance, 27*(3), 551–567. https://doi.org/10.1111/j.1540-6261.1972.tb00984.x

Goldsmith, J., Scheipl, F., Huang, L., Wrobel, J., Di, C., Gellar, J., Harezlak, J., McLean, M. W., Swihart, B., Xiao, L., Crainiceanu, C., Reiss, P. T., & Cui, E. (2026). *refund: Regression with functional data* (R package version 0.1-40) [Computer software]. https://doi.org/10.32614/CRAN.package.refund

Guevara, J., Bulavs, R., & Linares, O. (2026). *Algorithmic trading via AI/machine learning with R*. CRC Press. https://doi.org/10.1201/9781003750451

Henriksson, R. D., & Merton, R. C. (1981). On market timing and investment performance. II. Statistical procedures for evaluating forecasting skills. *Journal of Business, 54*(4), 513–533. https://doi.org/10.1086/296144

Hyndman, R. J., & Shang, H. L. (2010). Rainbow plots, bagplots, and boxplots for functional data. *Journal of Computational and Graphical Statistics, 19*(1), 29–45. https://doi.org/10.1198/jcgs.2009.08158

ISO. (2018). *ISO 31000:2018—Risk management: Guidelines*. International Organization for Standardization.

Kliger, D., & Gurevich, G. (2014). *Event studies for financial research: A comprehensive guide*. Palgrave Macmillan. https://doi.org/10.1057/9781137368799

Kokoszka, P., & Reimherr, M. (2017). *Introduction to functional data analysis*. CRC Press. https://doi.org/10.1201/9781315117416

Lo, A. W. (2002). The statistics of Sharpe ratios. *Financial Analysts Journal, 58*(4), 36–52. https://doi.org/10.2469/faj.v58.n4.2453

López de Prado, M. (2018). *Advances in financial machine learning*. Wiley.

López de Prado, M. (2026). *Sharpe ratio inference: A new standard for decision-making and reporting* (SSRN Working Paper No. 5520741). https://ssrn.com/abstract=5520741

López-Pintado, S., & Romo, J. (2009). On the concept of depth for functional data. *Journal of the American Statistical Association, 104*(486), 718–734. https://doi.org/10.1198/jasa.2009.0108

Mallamo, D. P., Hoang, H. P., Azarian, M. H., & Pecht, M. (2025). A predictive trading framework using functional linear discriminant analysis. In *2025 IEEE 15th Annual Computing and Communication Workshop and Conference (CCWC)* (pp. 366–375). IEEE. https://doi.org/10.1109/CCWC62904.2025.10903722

McNeil, A. J., Frey, R., & Embrechts, P. (2015). *Quantitative risk management: Concepts, techniques and tools* (Rev. ed.). Princeton University Press.

Ojo, O., Lillo, R., & Fernandez Anta, A. (2023). *fdaoutlier: Outlier detection tools for functional data analysis* (R package version 0.2.1) [Computer software]. https://doi.org/10.32614/CRAN.package.fdaoutlier

Pardo, R. (2008). *The evaluation and optimization of trading strategies* (2nd ed.). Wiley. https://doi.org/10.1002/9781119196969

Platen, E., & Heath, D. (2006). *A benchmark approach to quantitative finance* (Corrected printing, 2010). Springer. https://doi.org/10.1007/978-3-540-47856-0

R Core Team. (2025). *R: A language and environment for statistical computing*. R Foundation for Statistical Computing. https://www.R-project.org/

Ramsay, J. O., & Silverman, B. W. (1997). *Functional data analysis*. Springer. https://doi.org/10.1007/978-1-4757-7107-7

Rigby, R. A., & Stasinopoulos, D. M. (2005). Generalized additive models for location, scale and shape. *Journal of the Royal Statistical Society: Series C, 54*(3), 507–554. https://doi.org/10.1111/j.1467-9876.2005.00510.x

Rigby, R. A., Stasinopoulos, M. D., Heller, G. Z., & De Bastiani, F. (2020). *Distributions for modeling location, scale, and shape: Using GAMLSS in R*. CRC Press. https://doi.org/10.1201/9780429298547

Serinaldi, F. (2011). Distributional modeling and short-term forecasting of electricity prices by generalized additive models for location, scale and shape. *Energy Economics, 33*(6), 1216–1226. https://doi.org/10.1016/j.eneco.2011.05.001

Shang, H. L. (2017). Forecasting intraday S&P 500 index returns: A functional time series approach. *Journal of Forecasting, 36*(7), 741–755. https://doi.org/10.1002/for.2467

Sharpe, W. F. (1994). The Sharpe ratio. *Journal of Portfolio Management, 21*(1), 49–58. https://doi.org/10.3905/jpm.1994.409501

Stasinopoulos, M. D., Kneib, T., Klein, N., Mayr, A., & Heller, G. Z. (2024). *Generalized additive models for location, scale and shape: A distributional regression approach, with applications*. Cambridge University Press. https://doi.org/10.1017/9781009410076

Stasinopoulos, M. D., Rigby, R. A., Heller, G. Z., Voudouris, V., & De Bastiani, F. (2017). *Flexible regression and smoothing: Using GAMLSS in R*. Chapman & Hall/CRC. https://doi.org/10.1201/b21973

Sun, Y., & Genton, M. G. (2011). Functional boxplots. *Journal of Computational and Graphical Statistics, 20*(2), 316–334. https://doi.org/10.1198/jcgs.2011.09224

Ugwunze, N. B., Iworiso, J., Stasinopoulos, D. M., & Hossain, A. (2026). Distributional forecasting of the U.S. stock market with generalized additive models for location, scale and shape. *Journal of Data Analysis and Information Processing, 14*, 1–22. https://doi.org/10.4236/jdaip.2026.141001

Wong, A. (2026). Accurate inference on Sharpe ratios and testing their homogeneity via Bartlett-type correction. *Mathematics, 14*(19), Article 3526. https://doi.org/10.3390/math14193526

Wood, S. N. (2011). Fast stable restricted maximum likelihood and marginal likelihood estimation of semiparametric generalized linear models. *Journal of the Royal Statistical Society: Series B, 73*(1), 3–36. https://doi.org/10.1111/j.1467-9868.2010.00749.x

Wood, S. N. (2017). *Generalized additive models: An introduction with R* (2nd ed.). CRC Press. https://doi.org/10.1201/9781315370279

Wood, S. N., Pya, N., & Säfken, B. (2016). Smoothing parameter and model selection for general smooth models. *Journal of the American Statistical Association, 111*(516), 1548–1575. https://doi.org/10.1080/01621459.2016.1180986

Zakamulin, V. (2017). *Market timing with moving averages: The anatomy and performance of trading rules*. Palgrave Macmillan. https://doi.org/10.1007/978-3-319-60970-6